\documentclass[lettersize]{IEEEtran}
\usepackage{amsmath,amsfonts}
\usepackage{algorithmic}
\usepackage{array}
\usepackage[caption=false,font=normalsize,labelfont=sf,textfont=sf]{subfig}
\usepackage{textcomp}
\usepackage{stfloats}
\usepackage{url}
\usepackage{verbatim}
\usepackage{graphicx}
\usepackage{tabularx}
\usepackage{multirow}
\usepackage[font=footnotesize]{caption}
\begin{document}
\title{Energy-Calibrated Task-Oriented Communication for Cooperative Multi-UAV Edge Inference}
\author{Exaud~Tarimo,~\IEEEmembership{Graduate Student Member,~IEEE},~Huanlai~Xing*,~\IEEEmembership{Member,~IEEE},~Lexi~Xu,~\IEEEmembership{Senior Member,~IEEE},~Zonghai~Zhu,~and~Li~Feng
\thanks{Received 31 March 2026; revised 01 Sept 2026; accepted 04 Dec 2026.}
\thanks{This work is supported by Sichuan Science and Technology Program (2024NSFSC1472). (\textit{Corresponding author: Huanlai Xing.})\\
Exaud~Tarimo,~Huanlai~Xing,~Zonghai~Zhu,~and~Li~Feng are with the School of Computing and Artificial Intelligence, Southwest Jiaotong University, Chengdu 610031, China, and with the Engineering Research Center of Sustainable Urban Intelligent Transportation, Ministry of Education, Chengdu 611756, China (e-mail: hxx@home.swjtu.edu.cn).}
\thanks{Lexi Xu is with the Research Institute, China United Network Communications Corporation, Beijing 100048, China (e-mail: davidlexi@hotmail.com).}}

\maketitle

\begingroup
\renewcommand{\thefootnote}{}
\footnotetext{© 2026 IEEE. Personal use of this material is permitted. Permission from IEEE must be obtained for all other uses, in any current or future media, including reprinting/republishing this material for advertising or promotional purposes, creating new collective works, for resale or redistribution to servers or lists, or reuse of any copyrighted component of this work in other works.}
\endgroup

\begin{abstract}
Multi-UAV systems have emerged as key platforms for cooperative sensing and real-time edge intelligence in wireless networks. However, achieving reliable edge inference over constrained bandwidth and noisy wireless channels remains a fundamental challenge. Existing methods either transmit redundant multi-view features or rely on task-specific optimization objectives, which can compromise semantic consistency, particularly under low signal-to-noise ratio (SNR) conditions. To address these limitations, we propose an energy-calibrated semantic communication framework for multi-UAV systems, termed \texttt{ECSC-MUAV}, which enforces semantic alignment in the learned feature space. Specifically, a feature extractor maps observations into a shared representation space, followed by a lightweight encoder generating compact transmission features. To mitigate channel-induced distortions, we introduce an energy-based calibration module, \texttt{EnergyNet}, that models pairwise semantic compatibility between transmitted and received features, thereby promoting consistent representations across UAV observations. We further develop a selective retransmission strategy to progressively refine unreliable semantic features by requesting additional transmissions only for severely corrupted components, enabling adaptive robustness with minimal communication overhead. Experimental results demonstrate that \texttt{ECSC-MUAV} significantly improves inference accuracy and robustness under low-SNR conditions while reducing transmission cost compared to state-of-the-art methods. Our code is available at: \url{https://github.com/exaud40/ecsc-muav}.
\end{abstract}


\section{Introduction}
 \IEEEPARstart{C}ommunication systems have evolved from bit-accurate transmission, treating all bits equally, to semantic communication, focusing on conveying the meaning of the source. This evolution further extends to task-oriented communication, transmitting only the information required by the downstream task. Task-oriented designs are widely regarded as a building block of future networks in which sensing, communication, and computation are jointly orchestrated for multi-device edge intelligence \cite{wen2023task}, supporting distributed visual perception and low-latency collaborative inference in wireless networks \cite{9837474}. Such capabilities are valuable in dynamic applications such as disaster recovery and environmental monitoring, where rapid and flexible network deployment is required, enabled by the high mobility and infrastructure independence of UAV systems \cite{10843775}. In a cooperative multi-UAV configuration, multiple UAVs equipped with visual sensors observe an environment from different viewpoints and transmit captured information to an edge server for real-time inference \cite{10319388}. However, modern sensing modalities, such as high-resolution and hyperspectral cameras, generate high-dimensional data, which poses significant challenges for communication and computation in UAV systems. 
Direct transmission to the edge server incurs excessive communication cost and unacceptable latency.
Device-edge co-inference alleviates this challenge by performing partial inference on UAVs to extract task-relevant intermediate features, enabling the transmission of compact semantic representations. For instance, Li \textit{et al.}~\cite{10478867} proposed a joint learning and optimization framework that addresses the combinatorial model splitting problem using a deep reinforcement learning approach. Similarly, Jiao \textit{et al.}~\cite{10586815} proposed a task-oriented over-the-air computation framework that improves inference accuracy by maximizing a minimum pairwise discriminant gain and adaptively allocating transmit power across feature elements. Additionally, in \cite{11475213} adaptable and efficient task-oriented communication for edge intelligence is proposed. The method leverages the variational information bottleneck principle to substantially reduce communication costs and improve inference performance. Although the aforementioned strategy reduces communication cost, extending it to cooperative multi-UAV systems introduces two key challenges. First, multi-view observations exhibit strong correlations, and simultaneous transmission introduces significant redundancy, especially when feature representations remain high-dimensional. Second, in multi-UAV edge systems, both wireless transmission and onboard computation are limited by the UAV's battery capacity, imposing stringent onboard energy budgets. Although existing task-oriented communication methods significantly improve downstream inference accuracy, they do not guarantee semantic consistency across distributed observation settings \cite{9837474}. Conversely, reconstruction-based approaches focus on signal fidelity, which can lead to semantic mismatches and degraded task performance under severe channel impairments \cite{9746335}. As a result, feature representations received from different UAVs may become inconsistent under low-SNR conditions, degrading cooperative inference performance. \par

Energy-based models (EBMs)\footnote{Throughout this work, the term \emph{energy} in "energy-based model" and "energy score" refers to a learned scalar compatibility measure between two features. The latter is referred to as \emph{onboard energy} or \emph{power consumption}.} provide a principled solution for modeling structured relationships by assigning a scalar energy score to each configuration \cite{lecun2006tutorial}. Well-trained energy functions assign lower energy to configurations consistent with the underlying data distribution. This formulation enables flexible modeling of dependencies without normalization during training. We leverage the EBM formulation for image transmission \cite{11310481} to model the semantic alignment among extracted task-feature representations in cooperative multi-UAV task-oriented inference. Specifically, we define an energy function over feature pairs, where lower energy indicates stronger task-relevant consistency across UAV observations. Direct computation of the partition function is intractable, therefore, we adopt energy-score-based calibration objectives to avoid normalization. The main contributions of this work are summarized as follows: 
\begin{itemize} 
\item We propose ECSC-MUAV, a semantic communication framework for cooperative multi-UAV edge inference that jointly optimizes task accuracy and transmission efficiency, while keeping the onboard computation lightweight.
\item To accommodate the limited computational resources and onboard energy of UAVs, we design a lightweight encoder to extract compact, task-relevant representations from high-dimensional sensory inputs.
\item We introduce EnergyNet, an energy-based calibration module that enforces alignment between distributed transmitted features and the downstream inference task through structured energy minimization trained jointly with a progressive selective retransmission policy.
\item Extensive experiments demonstrate that the proposed framework achieves significant improvements in inference robustness and bandwidth efficiency compared with state-of-the-art semantic communication baselines under power-limited and low-SNR regimes.  
\end{itemize}

\begin{figure}[!t]
\centerline{\includegraphics[width=\columnwidth,keepaspectratio]{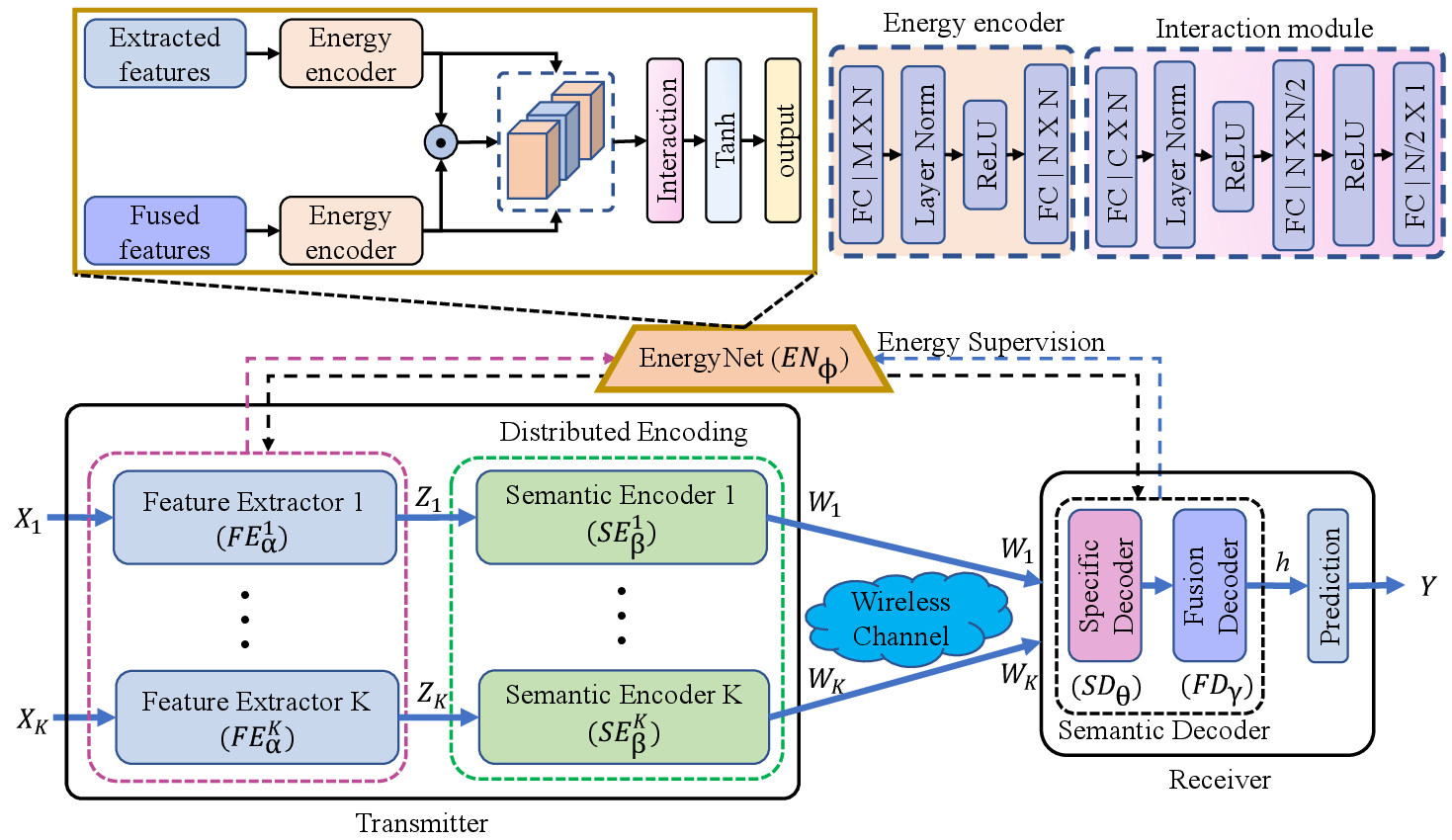}}
\caption{Architecture of the ECSC-MUAV}
\label{fig:system}
\vspace{-1em}
\end{figure}

\section{System Model}
As shown in Fig.\ref{fig:system}, we consider a distributed network comprising $K$ UAVs observing the same environment from different viewpoints and a single edge server. Each UAV captures an image of the environment, and performs local semantic processing to generate compressed feature representations suitable for transmission and follows a distributed encoding strategy to transmits compressed representations to the edge server. The edge server then reconstructs task-relevant features and aggregates multi-view information to perform cooperative inference. 

\subsection{Transmitter}
Each UAV processes its visual observation to generate a compact semantic representation for transmission. Specifically, each UAV captures an image $x_i \in \mathbb{R}^{C\times H\times W}$, where $C$, $H$, and $W$ denote the number of channels, height, and width, respectively.
Each UAV maps its observation to a fixed-dimensional semantic embedding
using a feature extractor $\mathrm{FE}_{\alpha}^{i}:\mathbb{R}^{C\times H\times W}\rightarrow\mathbb{R}^{d}$
with parameters $\alpha$, i.e.,
\begin{equation}
z_i = \mathrm{FE}_{\alpha}^{i}(x_i) \in \mathbb{R}^{d},\quad i=1,\dots,K.
\label{eq:fe}
\end{equation}
To obtain hierarchical semantic representations, the extracted features are further processed by a semantic encoder $SE_{\beta}^i(\cdot)$ consisting of multiple encoding levels. Let $L$ denote the total number of encoding stages. The first encoding stage $SE_{\beta}^{(0)}$ consists of a convolutional layer followed by a nonlinear activation function and performs an initial transformation of the extracted features as $z_i^{(0)} = SE_{\beta}^{(0)}(z_i)$. For deeper semantic abstraction and lower-dimensional representation, subsequent encoding stages progressively transform the feature representations through hierarchical processing as follows
\begin{equation}
z_i^{(l)} = SE_{\beta}^{(l)}(z_i^{(l-1)}), \quad l=1,\dots,L-1
\end{equation}
To satisfy the power constraint of the wireless channel, the encoded feature $w_i=z_i^{(L-1)}$ is normalized so that $\mathbb{E}\left[\|w_i\|^2\right]=1$. The normalized feature $w_i$ is then transmitted over the wireless channel.

\subsection{Wireless Channel}
Each UAV $i$ communicates with the edge server over an air-to-ground link whose state alternates between line-of-sight (LoS) and non-line-of-sight (NLoS) with probabilities $\Pr_{\mathrm{LoS}}$ and $1-\Pr_{\mathrm{LoS}}$, following the urban blockage model of \cite{6863654}. The mean path loss is the free-space loss plus the probability-weighted excess losses $\xi_{\mathrm{LoS}}$ and $\xi_{\mathrm{NLoS}}$, and small-scale fading follows a Nakagami-$m$ distribution, which covers Rayleigh ($m=1$) and approaches AWGN as $m\to\infty$. The received feature is
\begin{equation}
\hat{w}_i = \sqrt{G_i(t)}\,w_i + n_i, \qquad n_i\sim\mathcal{N}(0,\sigma^2 I), \quad i=1,\dots,K,
\end{equation}
where $G_i(t)$ combines path loss and fading and is constant within a transmission round. The received SNR is $\psi_i(t)=p_{\mathrm{tx}}G_i(t)/(B N_0)$, and the achievable rate $R_i(t)=B\log_2(1+\psi_i(t))$ determines the uplink time used in the latency analysis in Section~\ref{subsub:latency}.The end-to-end latency of a sample that stops at round
$\tau$ is
\begin{equation}
T_{\text{e2e}} = T_{\text{enc}} + \sum_{t=1}^{\tau}\big(T^{\text{up}}_{t} + T^{\text{srv}}_{t}\big)
+ \sum_{t=1}^{\tau-1} T^{\text{fb}}_{t},
\label{eq:latency}
\end{equation}
where $T_{\text{enc}}$ is the onboard time of the feature extractor and semantic encoder, $T^{\text{up}}_{t}=\max_k B_{k,t}/R_{\text{up}}+d/c$ is the uplink time of round $t$ ($B_{k,t}$ bits from UAV $k$, rate $R_{\text{up}}$, distance $d$), $T^{\text{srv}}_{t}$ is the server decoding, fusion, and confidence computation, and $T^{\text{fb}}_{t}=B_{\text{fb}}/R_{\text{dn}}+d/c$ is the feedback time carrying the $K$ activation bits and a stop or continue flag.

\subsection{Receiver}
The edge server is responsible for reconstructing and aggregating the semantic features received from multiple UAVs to perform the downstream task. Let $\hat{\mathbf{W}} = [\hat{w}_1, \hat{w}_2, \dots, \hat{w}_K]$ be the set of received features. These features are first processed by a specific decoder $\mathrm{SD}_{\theta}(\cdot)$ to recover semantic representation followed by a nonlinear fusion function $\mathrm{FD}_{\gamma}(\cdot)$ to obtain a joint semantic representation
\begin{equation}
h = \mathrm{FD}_{\gamma}(\hat{w}_1, \hat{w}_2, \dots, \hat{w}_K),
\label{eq:fd}
\end{equation}
where $\mathrm{FD}_{\gamma}(\cdot)$ denotes the fusion network with parameters $\gamma$, and $h \in \mathbb{R}^{d_h}$ represents the fused feature. The downstream inference task is performed using the task-specific prediction model $T_{\omega}(\cdot)$ defined as $\hat{y} = T_{\omega}(h)$ followed by a classifier to produce the output $Y = \mathcal{C}(\hat{y}),$ where $\mathcal{C}(\cdot)$ denotes the prediction head.

\begin{figure}[!t]
\centerline{\includegraphics[width=\columnwidth,height=\textheight,keepaspectratio]{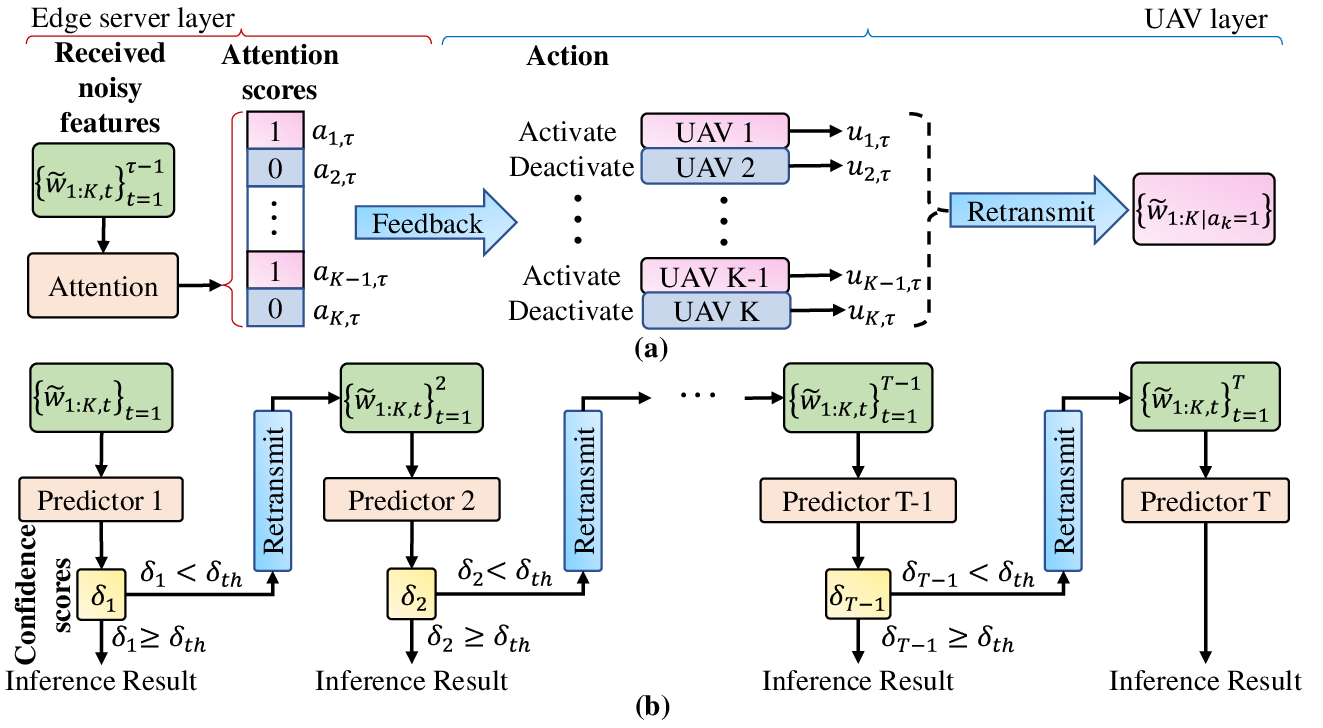}}
\caption{Selective retransmission policy. (a) Activation policy for determining which UAV should retransmit, and (b) stopping policy for guiding a UAV on when to terminate retransmission.}
\label{fig:selective}
\vspace{-1em}
\end{figure}

\section{Energy-Calibrated Semantic Alignment with Selective Retransmission}
In cooperative multi-UAV inference, multi-view observations exhibit strong semantic correlation, making simultaneous transmission of all features redundant and inefficient. Also, aggressive compression may distort task-relevant semantics and degrade inference performance. To address this, UAVs transmit semantic features over sequential communication rounds, while the edge server adaptively determines whether further transmissions are needed based on inference performance. An energy-based calibration module is introduced to evaluate semantic consistency, to guide selective retransmission, and to ensure the preservation of task-relevant information under constrained communication conditions.

\subsection{Energy-Calibrated Semantic Alignment}
Given an energy function $E_{\phi}(x)$, the corresponding probability density follows the Boltzmann distribution $p_{\phi}(x) = \exp(-E_{\phi}(x)) / Z_{\phi}$, for $Z_{\phi}$ represents the partition function. The energy functions assign lower energy scores to configurations consistent with the underlying data distribution. As shown in Fig.\ref{fig:system}, the aim is to measure semantic consistency between feature representations before and after communication. The high-level transmitted and reconstructed semantic features are shown in \eqref{eq:fe} and \eqref{eq:fd}, respectively. An energy network $E_{\phi}(\cdot,\cdot)$ is employed to measure semantic compatibility between feature pairs $(z_i, h_j)$. Specifically, features are first embedded into a shared latent space.
\begin{equation}
    \tilde{z}_i = EN_{\phi}^{a}(z_i), \quad \tilde{h}_j = EN_{\phi}^{a}({h_j}),
\end{equation}
The interaction captures second-order feature dependencies, allowing the energy model to encode multiplicative semantic relationships that are not represented by linear embeddings alone, and is modeled as
\begin{equation}
E_{ij} = EN_{\phi}^{b}\big([\tilde{z}_i,\tilde{h}_j,\tilde{h}_j \odot \tilde{z}_i]\big),
\end{equation}
where $\odot$ denotes element-wise multiplication. A lower energy score value indicates stronger semantic alignment. The energy network architecture and the margin-based contrastive loss
follow \cite{11310481}. To distinguish matched and mismatched pairs, for a  positive margin $m$, a contrastive energy loss is used and defined as
\begin{equation}
L_{\text{cont}} =
\frac{1}{K(K-1)}
\sum_{i=1}^{K}
\sum_{j \neq i}
\max(0, m + E_{ii} - E_{ij}),
\end{equation}

\subsection{Selective Semantic Retransmission}
\begin{figure}[!t]
\centerline{\includegraphics[width=\columnwidth,keepaspectratio]{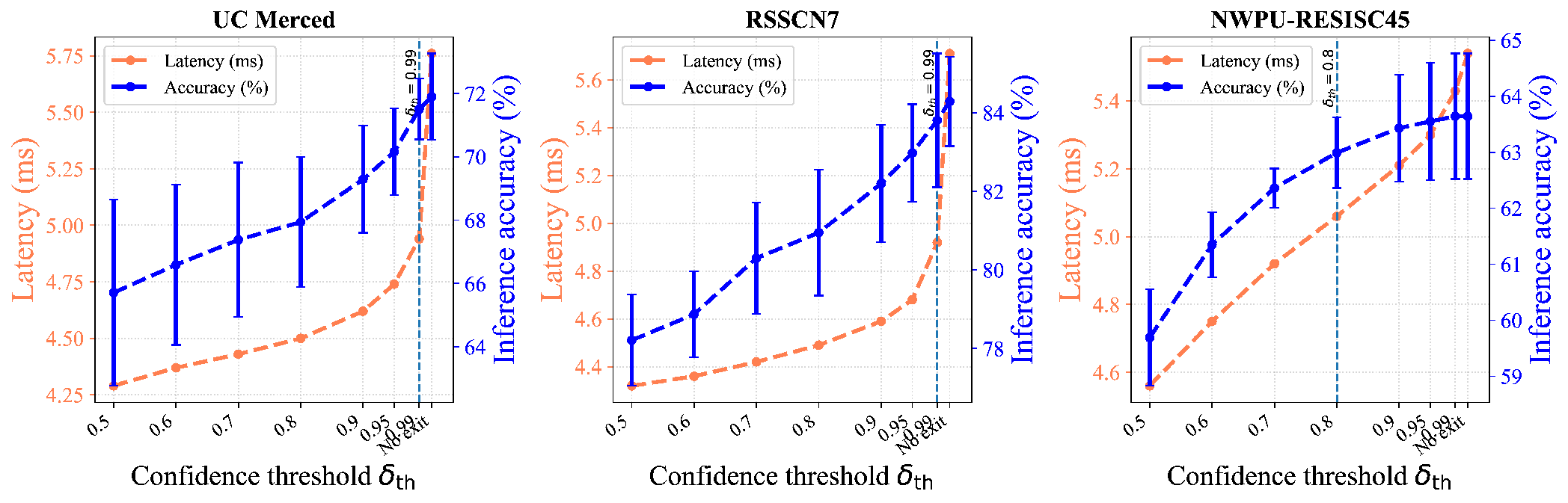}}
\caption{Average inference accuracy and end-to-end latency versus the confidence threshold $\delta_{\mathrm{th}}$ for ECSC-MUAV on UC Merced,  RSSCN7, and NWPU-RESISC45 under 10~dB AWGN. The vertical dashed lines indicate illustrative threshold choices based on the supplied test-set sweep}
\label{fig:delta_coding}
\vspace{-3mm}
\end{figure}

To improve inference accuracy, as shown in Fig.~\ref{fig:selective}, the retransmission policy is introduced, enabling the edge server to selectively request additional transmissions for unreliable or severely corrupted semantic components. If $W_k$ denote the encoded semantic representation of UAV $k$, which is partitioned into $T$ packets $W_k = [W_{k,1}, \dots, W_{k,T}].$ At transmission round $t$, if $a_{k,t} \in \{0,1\}$ is the activation indicator and $n_{k,t}$ denotes channel noise, the received feature is given by $\hat{W}_{k,t} = a_{k,t} W_{k,t} + n_{k,t}$. After $\tau$ rounds, the accumulated observations are $\mathcal{W}^{(\tau)} = \{\hat{W}_{1:K,t}\}_{t=1}^{\tau}.$ An intermediate prediction is obtained as $\hat{y}_{\tau} = T_{\omega}^{(\tau)}\big(\mathcal{W}^{(\tau)}\big).$ A confidence-based stopping criterion is adopted $\delta_{\tau} = \max(\hat{y}_{\tau}).$ The threshold $\delta_{th}$ is selected on a held-out validation set as the smallest value for which the accuracy drop relative to full transmission ($\tau=T$) is at most $\epsilon$ that maximizes accuracy subject to a latency budget. As shown in Fig. \ref{fig:delta_coding}, the accuracy-latency trade-off is obtained by sweeping $\delta_{th}$. If $\delta_{\tau} \geq \delta_{th}$, transmission terminates otherwise, additional packets are requested. To prioritize informative UAVs, an attention-based scheduling policy determines the activation variable $a_{k,\tau} = g_{k,\tau-1}\big(\mathcal{W}^{(\tau-1)}\big),$ where $g_{k,\tau-1}(\cdot)$ is a learnable function. To encourage compact representations, a sparsity regularization is imposed as
\begin{equation}
L_{\text{comp}} =
\frac{1}{K T}
\sum_{k=1}^{K} \sum_{t=1}^{T}
\frac{\|W_{k,t}\|_1}{|W_{k,t}|}.
\end{equation}
The  training objective jointly optimizes inference performance, communication efficiency, and semantic consistency as follows
\begin{equation}
\begin{aligned}
L = \mathbb{E} \Bigg[
& \sum_{\tau=1}^{T}
-\log p_{\omega_\tau}\big(y \mid \{\tilde{w}_{1:K,t}\}_{t=1}^{\tau}\big) \\
& + \eta
\sum_{k=1}^{K}
\sum_{t=1}^{T}
R_{\text{bit}}(\tilde{w}_{k,t})
\Bigg]
+ \lambda_{1} L_{\text{cont}} + \lambda_{2} L_{\text{comp}}.
\end{aligned}
\end{equation}
The first term measures the inference loss across all possible stopping stages, the second term penalizes the communication cost of retransmitted semantic packets, and the third term enforces semantic alignment through energy calibration. The parameters of the semantic encoder, attention module, predictors, and decoder network are jointly optimized using stochastic gradient descent with Monte Carlo sampling over minibatches.The activation policy adapts transmissions per UAV and per round, whereas the remaining system parameters are kept fixed in this work. Proof of theorems are deferred to supplementary material Appendix~A.

\begin{table}[t]
\begin{center}
\renewcommand{\arraystretch}{1.0}
\setlength{\tabcolsep}{4pt}
\centering
\caption{Comparison of the Cost and Average Accuracy of the Server-based Inference Method Across Different Datasets at 10~dB SNR with all $K{=}2$ UAVs transmitting under an AWGN channel.}
\label{tab:accuracy_comm_cost}
\begin{tabular}{|c|c|c|c|c|}
\hline
Method & Metric & UC Merced & RSSCN7 &  RESISC45\\
\hline
\multirow{2}{*}{RL-SC} 
& Accuracy & 68.90\% & 79.48\% & 60.15\%\\
& Comm. cost & 0.34KB & 2.31KB & 0.35KB\\
\hline
\multirow{2}{*}{Multi-UAV-SC} 
& Accuracy & 69.22\% & 80.76\% & 61.23\%\\
& Comm. cost & 0.39KB & 0.98KB & 0.46KB\\
\hline
\multirow{2}{*}{\textbf{ECSC-MUAV(ours)}} 
& Accuracy & 71.90\% & 84.29\% & 63.64\%\\
& Comm. cost & \textbf{0.109KB} & \textbf{0.188KB} & \textbf{0.125KB}\\
\hline
\end{tabular}
\end{center}
\vspace{-1em}
\end{table}

\section{Performance Evaluation}
\subsection{Experimental Setup}
We use UC Merced (2100 images, 21 classes)\cite{yang2010bag}, RSSCN7 (2800 images, 7 classes)\cite{7272047} and NWPU-RESISC45 (31500 images, 45 classes) \cite{cheng2017remote} datasets, resized to $256{\times}256$, with a fixed stratified 70/10/20\% for the first two (test sets of 420 and 560 images) and 540/60/100 images per class for NWPU-RESISC45 (test set of 4500 images). To emulate a cooperative $K$-UAV setting, each image is resized to $256{\times}256$ and partitioned into ($K$) overlapping strips, one per UAV. Each UAV receives an independent random square crop covering 50-80\% of the image's side length, resized to $128{\times}128$. Models are trained with Adam (learning rate $10^{-4}$, batch 32), $\lambda_1{=}0.1$, $\lambda_2{=}0.01$, $m{=}0.5$, for 100 epochs. The channel noise variance is varied within $\sigma^{2} \in [1 \times 10^{-2},~1]$ corresponding high-SNR LoS UAV-to-edge links and non-LoS obstruction, respectively. Each UAV $k$ processes its own view $x_k$ with a light feature extractor (4-Conv with batch norm and ReLU, a $1{\times}1$ conv, global average pooling, and a FC layer) to map the view to $d'{=}32$ features, $w_k=f_k(x_k)$, and the last FC layer performs the dimension reduction. The features are power-normalized and sent to the edge server over the channel. The server equalizes the received features under fading, concatenates the features of the UAVs that have transmitted, and passes them to a semantic decoder and a linear classifier, which outputs the class prediction. A frozen CLIP ViT-B/32 model\footnote{[Online]. Available: \url{https://huggingface.co/openai/clip-vit-base-patch32}} is used during training as a teacher in two of the three evaluated variants named ECSC-MUAV and cosine distillation. Its embedding of the full image is aligned with a projection of the fused server feature, so the encoders receive teacher guidance only through the FD. CLIP and the projection are not used during inference. As in \eqref{eq:latency}, $B{=}200$~kHz, 8-bit feedback, d= 1~km, $T_{enc}$ and  $T^{srv}_{t}$ are measured on the local GPU. The proposed ECSC-MUAV framework is compared with RL-SC \cite{10437643}, Multi-UAV-SC \cite{10925607}, EnergyNet-w/o, and Retrans-w/o. The EnergyNet-w/o and Retrans-w/o represent the proposed ECSC-MUAV with the EnergyNet module omitted and ECSC-MUAV without a retransmission policy, respectively. All experiments are implemented using Python 3.10 and PyTorch 2.5.1 on a Windows OS with one NVIDIA® GeForce® RTX 3080 and dual Intel® Xeon® E5-2673v3 CPUs.

\begin{figure}[!t]
\centering
\setlength{\tabcolsep}{0.5pt}
\renewcommand{\arraystretch}{0.8}

\captionsetup[subfloat]{font=footnotesize}

\begin{tabular}{rrr}
\subfloat{\includegraphics[width=0.32\columnwidth]{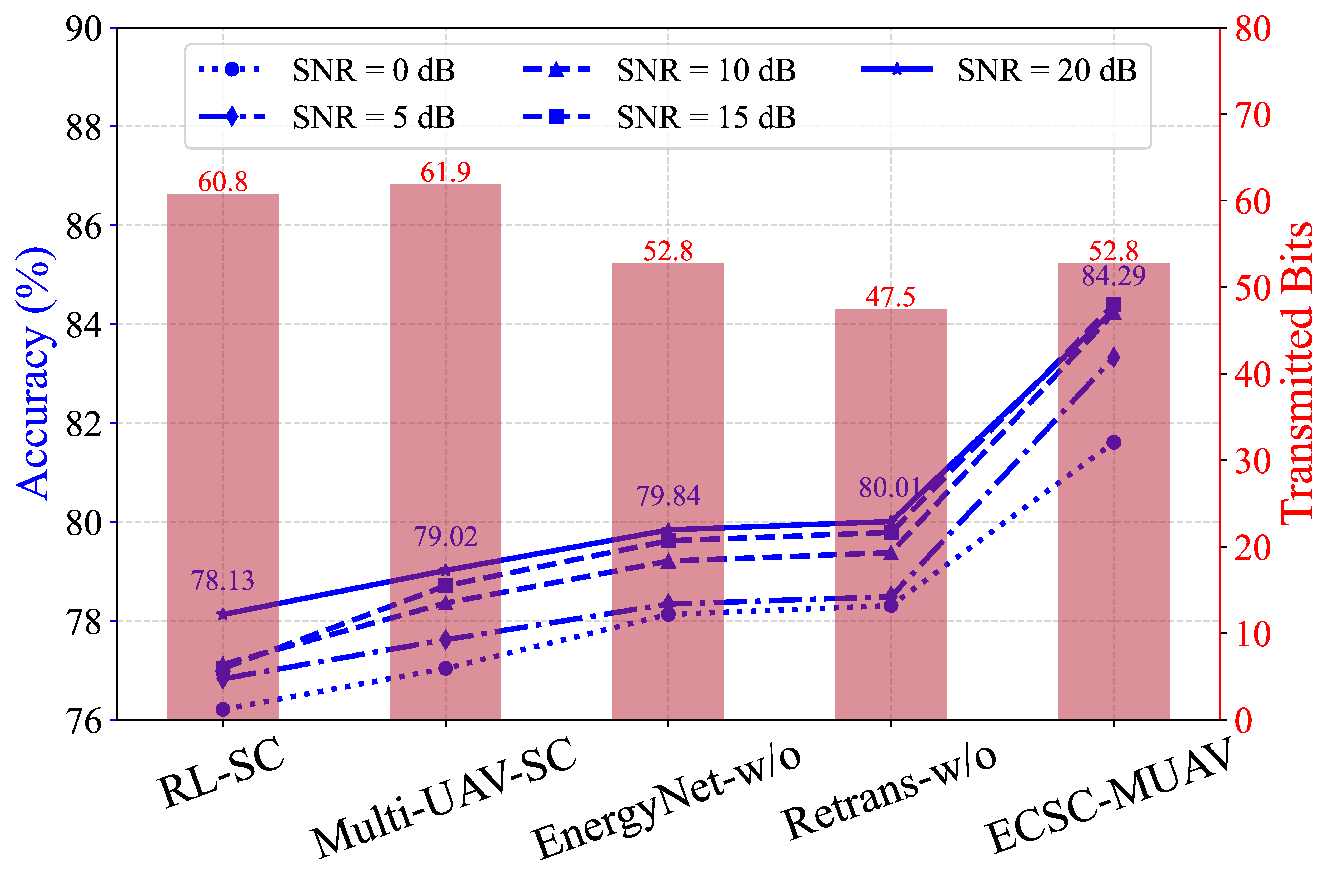}}
&
\subfloat{\includegraphics[width=0.32\columnwidth]{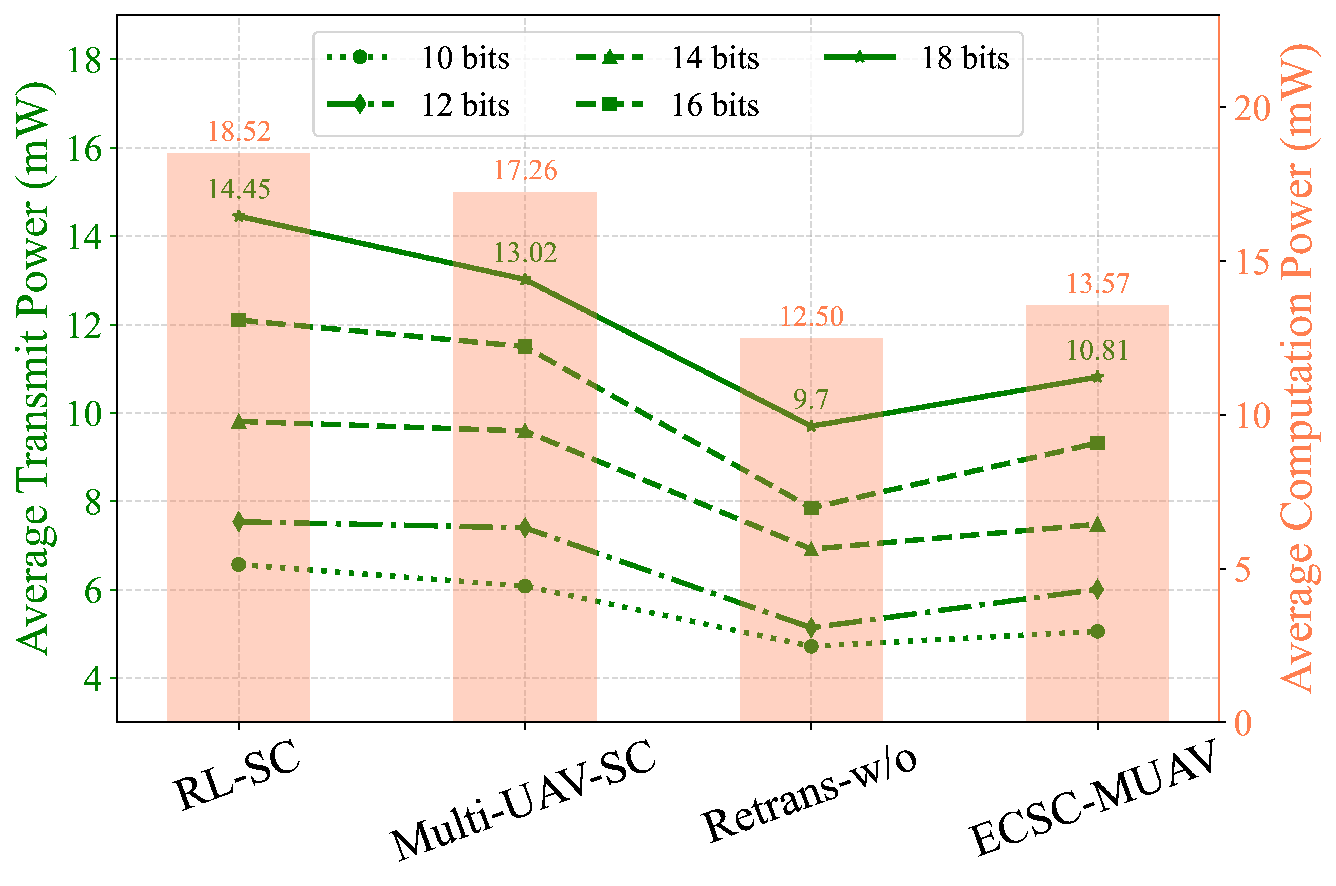}}
&
\subfloat{\includegraphics[width=0.32\columnwidth]{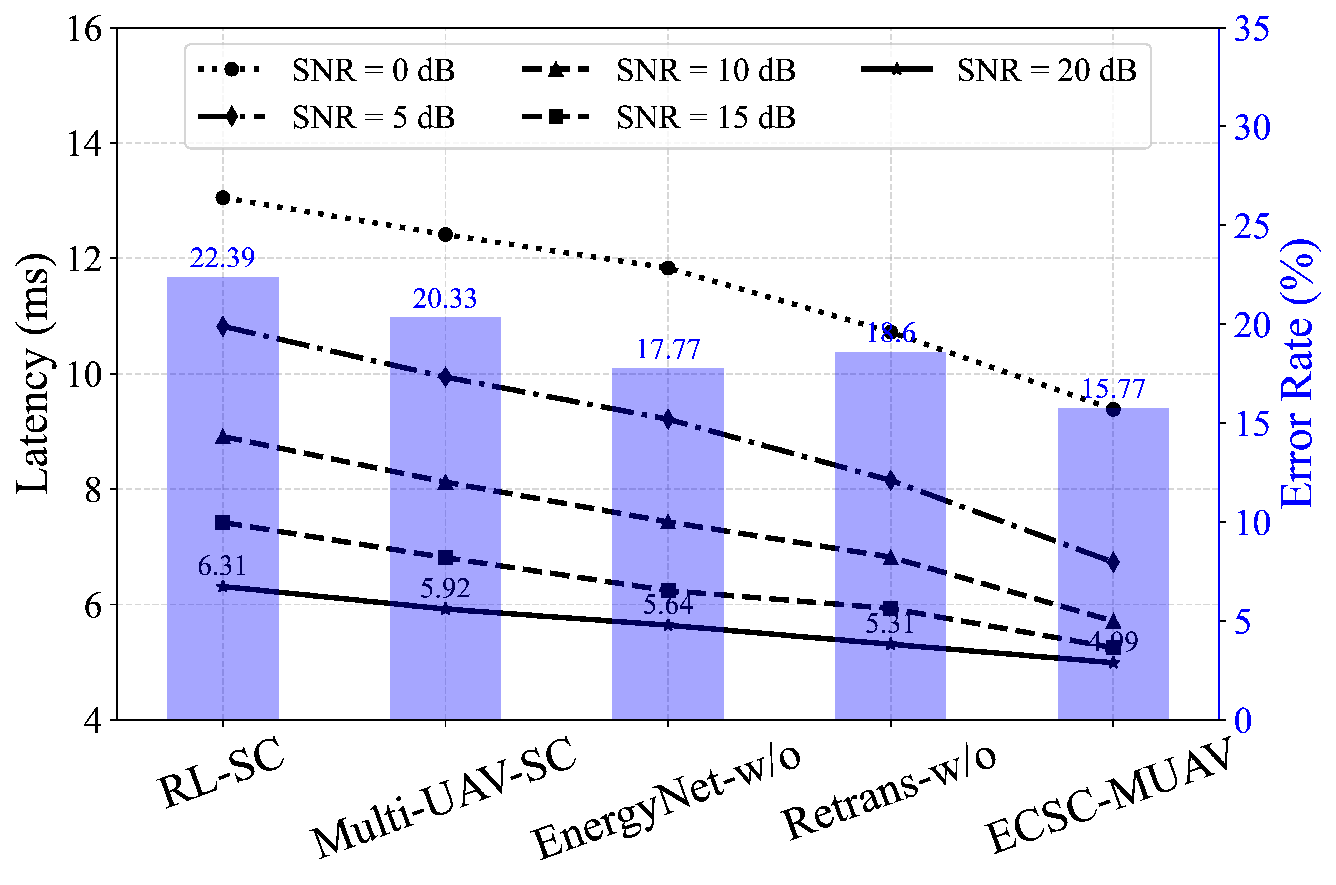}}
\end{tabular}
\vspace{-3mm}
\caption{Inference accuracy for the multi-view classification task under AWGN for $K = 2$ with all UAVs transmitting, average power consumption per UAV, and communication latency on the RSSCN7 dataset. (a) Accuracy and transmitted cost (bits) against SNR, (b) Average power per transmitted bit, (c) Latency and error rate against SNR.}
\label{fig:performance_comparison}
\vspace{-1em}
\end{figure}

\begin{figure}[!t]
\centering
\includegraphics[width=\linewidth]{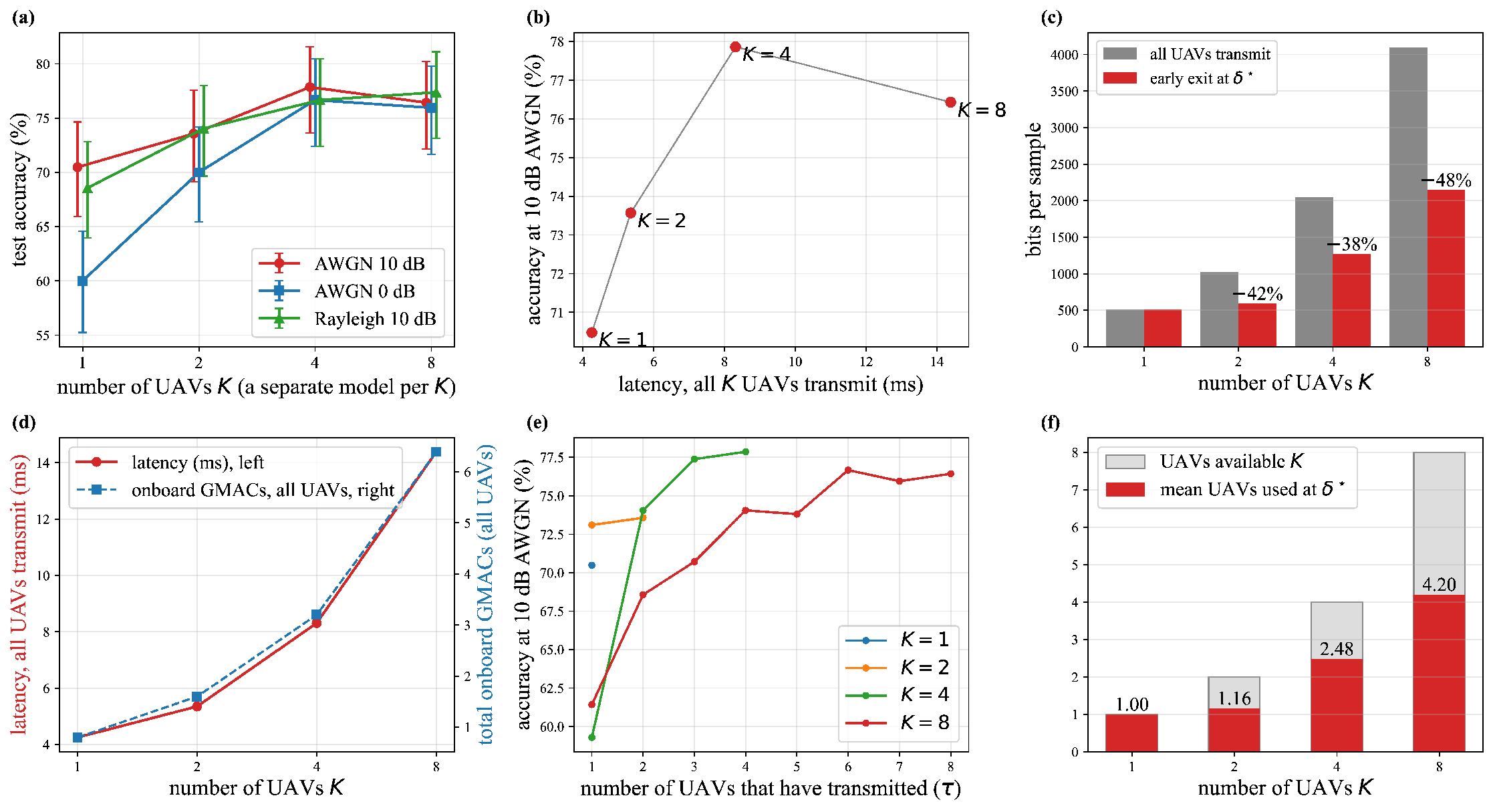}
\caption{Scalability evaluation of ECSC-MUAV on UC Merced using overlapping views: (a) Test accuracy under different channel conditions with all UAVs transmitting, with error bars indicating binomial 95\% confidence intervals. (b) Accuracy versus full-transmission latency at 10~dB AWGN. (c) Transmitted payload with full transmission and selective early exit. (d) Full-transmission latency and total onboard computation. (e) Accuracy as a function of the number of received UAV views. (f) Mean number of transmitting UAVs under early exit.}
\label{fig_kscale}
\end{figure}

\subsection{Experimental Analysis}
We compare ECSC-MUAV with four methods under varying SNRs in terms of inference accuracy, latency, error rate, and power consumption. Additional experimental results are deferred to supplementary material Appendix~B.
 
\subsubsection{Inference Accuracy}
As shown in Fig.~\ref{fig:performance_comparison}(a), ECSC-MUAV achieves the highest inference accuracy across all SNRs under both AWGN and Rayleigh fading channels. Its accuracy improves as SNR increases, demonstrating the effectiveness of the proposed semantic alignment and transmission strategy across different channel conditions. Although Rayleigh fading introduces additional channel impairments compared with AWGN, ECSC-MUAV maintains strong accuracy, indicating its robustness to fading. This performance is achieved with only 52.8 transmitted bits, 14.7\% fewer than Multi-UAV-SC, highlighting the benefits of semantically aware compression and rate-constrained learning in preserving task-relevant information while reducing transmission redundancy.

\subsubsection{Power Consumption}
In Fig.~\ref{fig:performance_comparison}(b), ECSC-MUAV consistently requires lower transmit and computational power than RL-SC and Multi-UAV-SC across all bit levels due to reduced transmitted features. ECSC-MUAV achieves a estimated power consumption of 53.57~mW, comparable to Retrans-w/o. However, it delivers significantly higher accuracy due to the retransmission policy. The computation cost scales with the number of retransmission rounds assigned to a specific UAV.

\subsubsection{Latency and Error Rate}
\label{subsub:latency}
Figs.~\ref{fig:performance_comparison}(c) present the latency and error-rate comparisons, respectively. At 0 dB SNR, ECSC-MUAV achieves a latency of 9.38 ms and an error rate of 15.71\%. The latency reduction is primarily attributed to progressive retransmission via $\tau$-learning, which avoids unnecessary retransmissions.

\subsubsection{Cost--Accuracy Trade-off}
Table~\ref{tab:accuracy_comm_cost} compares inference accuracy and communication cost across three datasets. ECSC-MUAV consistently achieves the highest accuracy while incurring the lowest communication cost. Specifically, it attains accuracies of 71.90\%, 84.29\%, and 63.64\% on UC Merced, RSSCN7, and RESISC45, respectively, with corresponding communication costs of only 0.109, 0.188, and 0.125 KB. These results demonstrate that the proposed scheme improves inference accuracy while substantially reducing transmission cost compared with RL-SC and Multi-UAV-SC.

\subsection{Scalability}
In Fig. \ref{fig_kscale} shows ECSC-MUAV evaluated for $K\in\{1,2,4,8\}$ with overlapping views on UC Merced. Accuracy at 10~dB AWGN rises from $70.5\%$ for $K{=}1$ to $77.9\%$ for $K{=}4$ and saturates at $76.4\%$ for $K{=}8$. At 0~dB, it rises from $60.0\%$ to $76.7\%$ and $76.0\%$, so the gain from additional UAVs is larger at the lower SNR. The onboard cost per UAV is constant $0.80$~GMACs, $6.39$~GMACs in total at $K{=}8$, whereas full-transmission latency grows from $4.25$ to $14.39$~ms, and moving from $K{=}4$ to $K{=}8$ adds $6.1$~ms without an accuracy gain. Early exit reduce $42\%$, $38\%$ and $48\%$ of the bits for $K{=}2,4,8$ at accuracy changes of $-0.7$, $-0.2$ and $+0.2$ \%. A model configured for larger $K$ is weaker when only a few UAVs have transmitted  i.e,. $59.3\%$ after the first UAV at $K{=}4$.

\section{Conclusion}
This work introduced an energy-calibrated multi-UAV semantic communication framework, termed ECSC-MUAV, to address semantic inconsistency and communication inefficiency over bandwidth-limited, noisy channels. The proposed EnergyNet enforces semantic alignment by modeling feature compatibility, and the selective retransmission policy adaptively refines unreliable semantic components. The lightweight semantic encoder enables compact and efficient feature representation under resource constraints. Simulation results show that ECSC-MUAV achieves superior accuracy, latency, and error-rate performance over AWGN and Rayleigh channels across varying SNRs. It requires fewer transmitted bits and lower transmit power than baseline methods while maintaining a competitive computational cost. In this work, the feature dimension, transmission ratio, and stopping threshold are fixed at design time. Jointly optimizing these parameters together with transmit power and the split point, for instance via Bayesian optimization and DRL \cite{li2026task}, and integrating sensing, communication, and computation resource management for multi-device edge AI, is a promising direction for future work.

\bibliographystyle{IEEEtran}
\bibliography{references}

@INPROCEEDINGS{11310481,
  author={Wang, Ziyu and Du, Yiming and Ning, Rui and Takabi, Daniel and Li, Lusi},
  booktitle={MILCOM 2025 - 2025 IEEE Military Communications Conference (MILCOM)}, 
  title={ECSC: Energy-Calibrated Semantic Communication}, 
  year={2025},
  volume={},
  number={},
  pages={1359-1364},
  doi={10.1109/MILCOM64451.2025.11310481}}

@ARTICLE{9837474,
  author={Shao, Jiawei and Mao, Yuyi and Zhang, Jun},
  journal={IEEE Transactions on Wireless Communications}, 
  title={Task-Oriented Communication for Multidevice Cooperative Edge Inference}, 
  year={2023},
  volume={22},
  number={1},
  pages={73-87},
  doi={10.1109/TWC.2022.3191118}}

@ARTICLE{7272047,
  author={Zou, Qin and Ni, Lihao and Zhang, Tong and Wang, Qian},
  journal={IEEE Geoscience and Remote Sensing Letters}, 
  title={Deep Learning Based Feature Selection for Remote Sensing Scene Classification}, 
  year={2015},
  volume={12},
  number={11},
  pages={2321-2325},
  doi={10.1109/LGRS.2015.2475299}}

@inproceedings{yang2010bag,
  title={Bag-of-visual-words and spatial extensions for land-use classification},
  author={Yang, Yi and Newsam, Shawn},
  booktitle={Proceedings of the 18th SIGSPATIAL international conference on advances in geographic information systems},
  pages={270--279},
  year={2010}
}

@article{lecun2006tutorial,
  title={A tutorial on energy-based learning},
  author={LeCun, Yann and Chopra, Sumit and Hadsell, Raia and Ranzato, M and Huang, Fujie and others},
  journal={Predicting structured data},
  volume={1},
  number={0},
  year={2006}
}

@ARTICLE{10319388,
  author={Li, Chunlin and Gan, Yongzheng and Zhang, Yong and Luo, Youlong},
  journal={IEEE Transactions on Network and Service Management}, 
  title={A Cooperative Computation Offloading Strategy With On-Demand Deployment of Multi-UAVs in UAV-Aided Mobile Edge Computing}, 
  year={2024},
  volume={21},
  number={2},
  pages={2095-2110},
  doi={10.1109/TNSM.2023.3332899}}

@ARTICLE{10478867,
  author={Li, Xian and Bi, Suzhi},
  journal={IEEE Transactions on Wireless Communications}, 
  title={Optimal AI Model Splitting and Resource Allocation for Device-Edge Co-Inference in Multi-User Wireless Sensing Systems}, 
  year={2024},
  volume={23},
  number={9},
  pages={11094-11108},
  doi={10.1109/TWC.2024.3378418}}

@ARTICLE{10586815,
  author={Jiao, Xiang and Wen, Dingzhu and Zhu, Guangxu and Jiang, Wei and Luo, Wu and Shi, Yuanming},
  journal={IEEE Transactions on Vehicular Technology}, 
  title={Task-Oriented Over-the-Air Computation for Edge-Device Co-Inference With Balanced Classification Accuracy}, 
  year={2024},
  volume={73},
  number={11},
  pages={17818-17823},
  doi={10.1109/TVT.2024.3422418}}

@INPROCEEDINGS{9746335,
  author={Yang, Mingyu and Kim, Hun-Seok},
  booktitle={ICASSP 2022 - 2022 IEEE International Conference on Acoustics, Speech and Signal Processing (ICASSP)}, 
  title={Deep Joint Source-Channel Coding for Wireless Image Transmission with Adaptive Rate Control}, 
  year={2022},
  volume={},
  number={},
  pages={5193-5197},
  doi={10.1109/ICASSP43922.2022.9746335}}

@INPROCEEDINGS{10437643,
  author={Si, Peiyuan and Zhao, Jun and Lam, Kwok-Yan and Yang, Qing},
  booktitle={GLOBECOM 2023 - 2023 IEEE Global Communications Conference}, 
  title={UAV-Assisted Semantic Communication with Hybrid Action Reinforcement Learning}, 
  year={2023},
  volume={},
  number={},
  pages={3801-3806},
  doi={10.1109/GLOBECOM54140.2023.10437643}}

@ARTICLE{10925607,
  author={Liu, Shuai and Yang, Helin and Zheng, Mengting and Xiao, Liang},
  journal={IEEE Transactions on Mobile Computing}, 
  title={Multi-UAV-Assisted MEC in Internet of Vehicles With Combined Multi-Modal Semantic Communication Under Jamming Attacks}, 
  year={2025},
  volume={24},
  number={8},
  pages={7600-7614},
  doi={10.1109/TMC.2025.3550965}}

@ARTICLE{10843775,
  author={Xu, Jianwen and Ota, Kaoru and Dong, Mianxiong},
  journal={IEEE Wireless Communications Letters}, 
  title={Ideas in the Air: Unmanned Aerial Semantic Communication for Post-Disaster Scenarios}, 
  year={2025},
  volume={14},
  number={6},
  pages={1598-1602},
  doi={10.1109/LWC.2025.3530760}}

@article{li2026task,
  title={Task-oriented computation offloading for edge inference: An integrated Bayesian optimization and deep reinforcement learning framework},
  author={Li, Xian and Bi, Suzhi and Zhang, Ying-Jun Angela},
  journal={IEEE Transactions on Mobile Computing},
  year={2026},
  publisher={IEEE}
}

@article{wen2023task,
  title={Task-oriented over-the-air computation for multi-device edge AI},
  author={Wen, Dingzhu and Jiao, Xiang and Liu, Peixi and Zhu, Guangxu and Shi, Yuanming and Huang, Kaibin},
  journal={IEEE Transactions on Wireless Communications},
  volume={23},
  number={3},
  pages={2039--2053},
  year={2023},
  publisher={IEEE}
}

@ARTICLE{6863654,
  author={Al-Hourani, Akram and Kandeepan, Sithamparanathan and Lardner, Simon},
  journal={IEEE Wireless Communications Letters}, 
  title={Optimal LAP Altitude for Maximum Coverage}, 
  year={2014},
  volume={3},
  number={6},
  pages={569-572},
  doi={10.1109/LWC.2014.2342736}}

@article{cheng2017remote,
  title={Remote sensing image scene classification: Benchmark and state of the art},
  author={Cheng, Gong and Han, Junwei and Lu, Xiaoqiang},
  journal={Proceedings of the IEEE},
  volume={105},
  number={10},
  pages={1865--1883},
  year={2017},
  publisher={IEEE}
}

@ARTICLE{11475213,
  author={Tarimo, Exaud and Xing, Huanlai and Xu, Lexi and Peng, Jincheng and Feng, Li},
  journal={IEEE Transactions on Network Science and Engineering}, 
  title={Adaptable Variational Information Bottleneck for Task-Oriented Edge Inference}, 
  year={2026},
  volume={13},
  number={},
  pages={8574-8592},
  doi={10.1109/TNSE.2026.3681230}}
\end{document}